\documentclass[sigconf]{acmart}

\usepackage{array}
\usepackage{algorithm}
\usepackage{algpseudocode}
\usepackage{tikz}
\usepackage{xurl}        
\usepackage{placeins}
\usetikzlibrary{positioning,arrows.meta,calc,shapes.geometric,fit}

\newcolumntype{R}[1]{>{\raggedright\arraybackslash}p{#1}}
\newcommand{\op}[1]{\textsc{#1}}
\newcommand{\ep}[2]{\texttt{#1}~\path{#2}}
\algrenewcommand\algorithmicindent{0.9em}

\AtBeginDocument{}
\setcopyright{none}
\renewcommand\footnotetextcopyrightpermission[1]{}
\acmConference[AGORA @ WWW '27]{International Workshop on Architectures, Governance, Orchestration and Reasoning for the Agentic Web, at The Web Conference 2027}{May 10, 2027}{Dublin, Ireland}
\begin{document}
\title{Can Data Flows Be Tracked and Governed Across Systems? Towards an Interoperable Data Flow Protocol for Digital Public Infrastructures, Distributed Systems and AI Agents}

\author{Chethana Prasad Kabgere}
\email{chethana.prasadk@iiitb.ac.in}
\affiliation{\institution{Web Science Lab, IIIT Bangalore}\city{Bengaluru}\country{India}}
\author{Srinath Srinivasa}
\email{sri@iiitb.ac.in}
\affiliation{\institution{Web Science Lab, IIIT Bangalore}\city{Bengaluru}\country{India}}

\begin{abstract}
Personal data is shared across organisations, borders, and increasingly, AI agents and models, under laws that differ by jurisdiction and sector but share a common foundation: a stated purpose, a lawful basis, rights of withdrawal, and accountability. Protocols such as HTTP and India's Unified Payments Interface (UPI) demonstrate how shared specifications enable interoperability across independently developed systems and applications.We propose a similar approach for consent-bound data exchange, enabling interoperable data exchange platforms, data controllers, processors and recipients to implement a common Data Flow Protocol across Digital Public Infrastructure (DPI) ecosystems, including systems involved in AI-driven data processing and derivation.We view consent as a privilege associated with the data we own, and granting consent for data sharing as extending the privilege attached to that data. Consent is commonly treated as a checklist maintained by the data collector. Machine-readable representation of data-flow semantics, encompassing exchange conditions, jurisdictional constraints, obligations, artifact metadata and security requirements, is rarely supported across independently operating systems. This limitation becomes particularly significant in an agentic Web, where agents request and transfer data, and models may subsequently be trained on it.In this paper, we demonstrate how AnumatiDPI, a consent-bound data exchange protocol built on the X-node architecture, can be formalised as an interoperable protocol, and how different stakeholders and agentic systems can be built on top of it. SaRaDE, a web application built around the protocol's operations, together with a reference simulation of the specification, demonstrates aspects of the protocol in operation and illustrates how informed data sharing and consent-related privileges can be managed. 
\end{abstract}

\maketitle

\section{Introduction}
Personal data moves between organisations, across borders and, increasingly, into AI systems, and each movement is bounded by law. The laws differ by jurisdiction and sector: the GDPR in the European Union~\cite{gdpr}, the DPDP Act in India~\cite{dpdp}, the CCPA and CPRA in California~\cite{ccpa}, the LGPD in Brazil~\cite{lgpd}, the PIPL in China~\cite{pipl}, the PDPA in Singapore~\cite{pdpa}, and sectoral regimes such as HIPAA~\cite{hipaa} and FERPA~\cite{ferpa}. They differ on when consent is the basis and in what form, but most share a core: a stated purpose, a lawful basis, rights to withdraw or object, care for children, conditions on transfer, and accountability.

Interoperability across independently developed digital systems is enabled by shared protocols and specifications operating at different layers of the technology stack. HTTP provides a common application-layer protocol for communication across the Web, while OAuth 2.0 provides a standard framework for delegated authorisation and OpenID Connect extends it with federated identity. TLS establishes secure communication channels between systems. These standards allow independently developed applications and services to communicate, authenticate, authorise access and exchange information without requiring a common implementation. Digital public infrastructure for payments offers a complementary example at the ecosystem level. India's Unified Payments Interface (UPI), launched in 2016~\cite{upi}, is an open specification implemented by banks and multiple competing applications, allowing users to transact across participating institutions irrespective of the application they use. The IMF counts more than 200 applications on the platform and attributes much of its growth to this interoperability~\cite{imf}. The BIS highlights its open architecture, zero fees for users, and simple identifiers and QR codes~\cite{bis}, while the operator introduced BHIM as a public application to support adoption~\cite{imf}. UPI thus reached widespread adoption not as a single product, but as a shared protocol implemented by multiple products. Similar approaches to interoperable instant payments can be seen in Pix, FedNow, SEPA Instant, Faster Payments and PayNow~\cite{pix,fednow,sepa,fps,paynow}.

Consent for data sharing could follow the same pattern. The DPDP Act already provides for consent managers: registered persons who act as a single point of contact through an accessible, transparent and interoperable platform~\cite{dpdp}, with conditions set in the Rules~\cite{dpdprules}. How a consent manager should be built is addressed there. What we have not found is a common technical protocol through which consent managers, holders and requesters interoperate. We suggest many consent managers, as there are many UPI apps, and one protocol that all implement. Open banking~\cite{psd2,aa} is the closest precedent, but it serves financial data, within one regime, one hop at a time.

AI systems and agents add to the case. Models are trained on personal data, retrieval-augmented systems~\cite{lewis} read it when a question is answered, federated learning~\cite{mcmahan} moves updates and not records, and agents call tools and hand work to other agents. MCP and A2A standardise how agents reach tools and one another~\cite{mcp,a2a}; as we read them, they leave the terms of personal-data use to the applications built on them. These uses create derived artifacts, such as embeddings, indices and weights, that carry information from the data onward. The EU AI Act~\cite{aiact} sets obligations on the data used by some AI systems and, to our reading, does not specify how consent travels with data.

This paper takes the viewpoint of the data and treats data, AI models and agents as parts of one flow on the Web. Four names are used with distinct meanings. The \emph{X-node architecture}~\cite{xnode} is the underlying architecture, which we assume and do not restate. The \emph{Consent and Data Flow Protocol} is the interoperability approach: many consent managers, holders and requesters implementing one protocol. \emph{AnumatiDPI} is the protocol we propose under that approach, built on X-node. \emph{SaRaDE} is a demonstration application. Our main contribution is the protocol, obtained by casting X-node as layers, objects, messages, algorithms and states (Section~\ref{sec:protocol}), with a pattern for building holders, consent managers, applications, agents and model pipelines over it. Eight observations on India's education infrastructure (Section~\ref{sec:obs}) motivate the design, and a live web application and a simulation exercise it (Section~\ref{sec:demo}).

\section{Consent Today and the Flows of Agents}\label{sec:today}
\textbf{How consent is often collected.} On a job portal, a shop or an app, consent is commonly collected where data is first taken: a tick box, an ``I agree'' button, an ``I agree with certain exceptions'' option, a cookie banner or toggles. The answer is yes or no, sometimes per category, and what is recorded depends on how the notice is designed~\cite{utz,nouwens}. The collector typically stores it as a flag or row in its own database, and the data then moves on to processors, partners, model pipelines and agents through ordinary transfers. The consent record does not travel with the data, and the receiver does not check it.

\textbf{Standards cover parts of the problem.} OAuth bounds an application's access, the IAB TCF passes consent choices as a string, consent receipts standardise a record, and India's DEPA, closest in aim, proposes consent artefacts and managers~\cite{rfc6749,tcf,kantara,depa}. As we read this and related work (Appendix~\ref{app:related}), none addresses purpose, derivation, several laws and chains of agents together.

\textbf{What agents and AI systems add.} Consider a dataset containing facial images of thousands of individuals, initially collected with consent for identity verification. \emph{New uses:} that consent does not automatically extend to training, fine-tuning, indexing, retrieval or evaluation of AI models, as each involves a distinct purpose. \emph{Derivation:} models trained on these images may retain information about individuals in their embeddings and weights. Deleting an original image does not necessarily remove what a model has learned~\cite{carlini}, while removing an individual's influence through machine unlearning remains an open problem~\cite{unlearn}. \emph{Autonomy:} AI agents may independently request facial data, requiring consent conditions to be machine-readable and verifiable before each release. \emph{Chaining:} agents may transfer images or derived embeddings to other agents and services, potentially extending their use beyond the original consent and across multiple legal jurisdictions.

\section{Observations from India's Education DPI}\label{sec:obs}
We read published specifications, regulations and judicial directions for five platforms of India's education digital public infrastructure: DigiLocker, the National Academic Depository (NAD), the Academic Bank of Credits (ABC), the APAAR identifier and SWAYAM. Most data principals here are children. For eight flows we recorded the nearest X-node operation and four properties (granularity, validity, purpose, withdrawal), coded Yes, Partial, No or n.d.\ (no documentation found). In our coding no flow is rated Yes on any property. One author coded, and the coding describes data models, not legal compliance. The eight resulting observations (Appendix~\ref{app:obs}, Table~\ref{tab:obs}) shape the design: terms must attach to every flow, including deposits (O1); purpose and use must be checked at release (O2); withdrawal needs a declared effect followed through lineage (O3); each linkage needs its own revocable connection (O4); capacity must change at majority (O5); terms must be per flow (O6); refusal and per-linkage choice must be built into messages (O7); and statutory flows must be visible and bounded (O8).

The survey did not examine AI use, so the following are implications for design, not findings. With deposits (O1), nothing separates a service use from a training use. A purpose that is a label (O2) cannot tell an agent from a human reader. Withdrawal of future access only (O3) leaves datasets and weights untouched, and a parent's consent not carried to majority (O5) could persist in a model trained on a child's data.

\section{Protocol and Methodology}\label{sec:protocol}
\subsection{Constructing the protocol}
A protocol, such as UPI or HTTP, is fixed by its parties, objects, messages, states and the checks each party must make. We construct AnumatiDPI by fixing these five elements over X-node, guided by the observations above. X-node supplies lockers; connections with a lifecycle (published, established, live, closed or revoked); the artifacts they move (i-, s- and v-nodes, for source, conferred or pledged, and access artifacts); and the operations on them (share, confer, transfer, collateral, and their undoing). We then add what a consent protocol needs: standard roles with many consent managers, law profiles, use classes, lineage, delegation chains and a held state.

The casting is direct. X-node's agents become \emph{participants}: principal, consent manager, holder, requester and registry operator. A locker becomes a holder endpoint with a \emph{Mediation Point} that applies the release rule. Connections become consent transactions, with a held state at a capacity change. Obligations, validity and direction become terms carried in messages. Each movement of an artifact, and each undoing, becomes one message, and derived artifacts gain a lineage record.

\subsection{Components and their interactions}\label{sec:components}
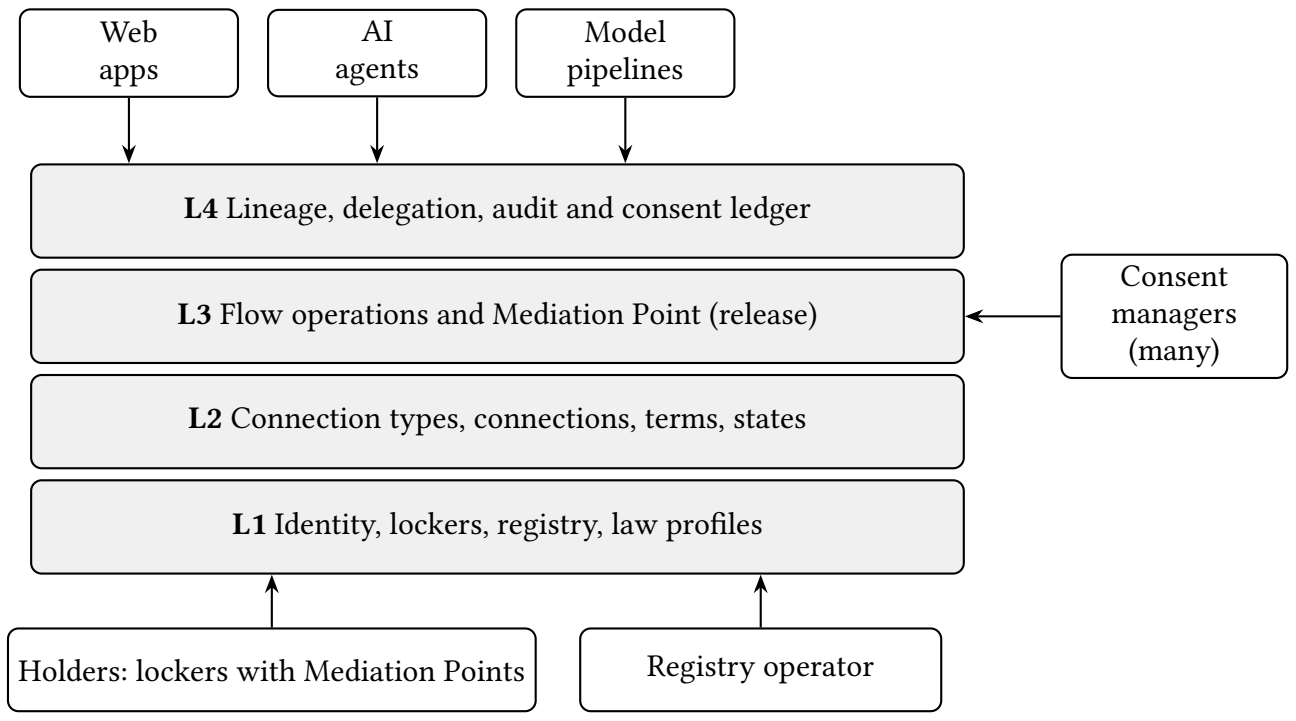
\begin{figure}[tb]
\centering
\resizebox{\linewidth}{!}{%
\begin{tikzpicture}[
 bx/.style={draw,rounded corners=2pt,minimum height=0.55cm,font=\scriptsize,align=center,inner sep=2pt},
 ly/.style={draw,fill=gray!12,rounded corners=2pt,minimum width=6.2cm,minimum height=0.62cm,font=\scriptsize,align=center,inner sep=2pt},
 ar/.style={<->,-{Stealth[length=3.5pt]},thin}]
\node[bx,minimum width=1.45cm] (a1) at (-2.45,2.95) {Web\\apps};
\node[bx,minimum width=1.45cm] (a2) at (-0.8,2.95) {AI\\agents};
\node[bx,minimum width=1.45cm] (a3) at (0.85,2.95) {Model\\pipelines};
\node[ly] (L4) at (0,1.9) {\textbf{L4} Lineage, delegation, audit and consent ledger};
\node[ly] (L3) at (0,1.2) {\textbf{L3} Flow operations and Mediation Point (release)};
\node[ly] (L2) at (0,0.5) {\textbf{L2} Connection types, connections, terms, states};
\node[ly] (L1) at (0,-0.2) {\textbf{L1} Identity, lockers, registry, law profiles};
\node[bx,minimum width=1.5cm] (cm) at (4.5,1.2) {Consent\\managers\\(many)};
\node[bx,minimum width=3.2cm] (ho) at (-1.5,-1.15) {Holders: lockers with Mediation Points};
\node[bx,minimum width=2.4cm] (rg) at (1.75,-1.15) {Registry operator};
\foreach \n in {a1,a2,a3} \draw[ar] (\n.south) -- (\n.south |- L4.north);
\draw[ar] (cm.west) -- (L3.east|-cm.west);
\draw[ar] (ho.north) -- (ho.north |- L1.south);
\draw[ar] (rg.north) -- (rg.north |- L1.south);
\end{tikzpicture}}
\caption{Four protocol layers. Applications, agents and model pipelines sit above, consent managers beside, holders and the registry below.}\label{fig:stack}
\Description{Four stacked layers L1 to L4. Web apps, AI agents and model pipelines connect from above, many consent managers from the side, and holders and the registry operator from below.}
\end{figure}

The components form four layers (Figure~\ref{fig:stack}). L1 holds identity, lockers, the registry and law profiles; L2 holds connection types, connections, terms and states; L3 performs flow operations and mediated release; and L4 keeps lineage, delegation, audit and the consent ledger. Applications, agents and model pipelines sit above as requesters. Consent managers sit beside the layers and act for the principal, while holders and the registry operator sit below. The application or agent owns its workflow, and the protocol owns identity, custody, consent and provenance (Appendix~\ref{app:build}).

Four objects are exchanged. A \emph{connection type} is a bilateral template stating, for each direction, which artifacts are owed by which operation, the validity, and whether more data may later travel on the connection (example in Appendix~\ref{app:spec}). A \emph{connection} instantiates a type with terms: basis, applicable laws, purpose, use class, validity, subset, forbidden post-conditions and capacity chain. An \emph{artifact reference} names an x-node in a locker, so data is shared by reference, not copied. A \emph{record} is an audit or lineage entry.

\subsection{Establishing a connection}\label{sec:establish}
Establishment proceeds in four steps. First, the parties authenticate and link their lockers, and requesters are registered for the purposes and use classes they may claim; SaRaDE links lockers with OAuth~2.0 and PKCE, so it never sees locker credentials. Second, the requester \emph{publishes} a connection type or terms. Third, the consent manager \emph{establishes} a connection by relaying a signed decision or a declared statutory basis. The terms must satisfy every applicable law profile, and a minor under any applicable law is represented by a guardian. Fourth, each party \emph{fulfils} its obligations by sharing or conferring artifacts, and the connection becomes live only when both have done so. An established connection is therefore an agreement on terms, not yet permission to read.

\subsection{Evaluating consent}\label{sec:eval}
\begin{figure}[tb]
\centering
\begin{tikzpicture}[
 q/.style={draw,rounded corners=2pt,text width=4.4cm,minimum height=0.46cm,font=\scriptsize,align=center,inner sep=2pt},
 ar/.style={-{Stealth[length=3.5pt]},thin},
 lb/.style={font=\tiny,inner sep=1.5pt}]
\node[q] (r0) at (0,0) {Request arrives};
\node[q] (r1) at (0,-0.75) {Connection live, not held?};
\node[q] (r2) at (0,-1.5) {Within validity?};
\node[q] (r3) at (0,-2.25) {Operation, subset, purpose, use in terms?};
\node[q] (r4) at (0,-3) {Requester registered?};
\node[q] (r5) at (0,-3.75) {Capacity chain valid?};
\node[q,fill=green!10] (rel) at (0,-4.5) {RELEASE and log};
\node[q,fill=red!8,text width=1.6cm] (ref) at (4.5,-2.25) {REFUSE and log};
\draw[ar] (r0)--(r1);
\foreach \a/\b in {r1/r2,r2/r3,r3/r4,r4/r5,r5/rel} \draw[ar] (\a)--node[lb,right]{yes}(\b);
\foreach \a in {r1,r2,r4,r5} \draw[thin,dashed] (\a.east) -- node[lb,above]{no} (3,0 |- \a.east);
\draw[thin,dashed] (3,-0.75) -- (3,-3.75);
\draw[ar,dashed] (r3.east) -- node[lb,above,pos=0.2]{no} (ref.west);
\end{tikzpicture}
\caption{The release decision of Algorithm~\ref{alg:consent-protocol}. The checks are conjunctive, so their order does not change the outcome.}\label{fig:flow}
\Description{A request passes through five checks: connection live and not held, within validity, operation and purpose within terms, requester registered, capacity chain valid. All yes leads to release; any no leads to refusal and logging.}
\end{figure}
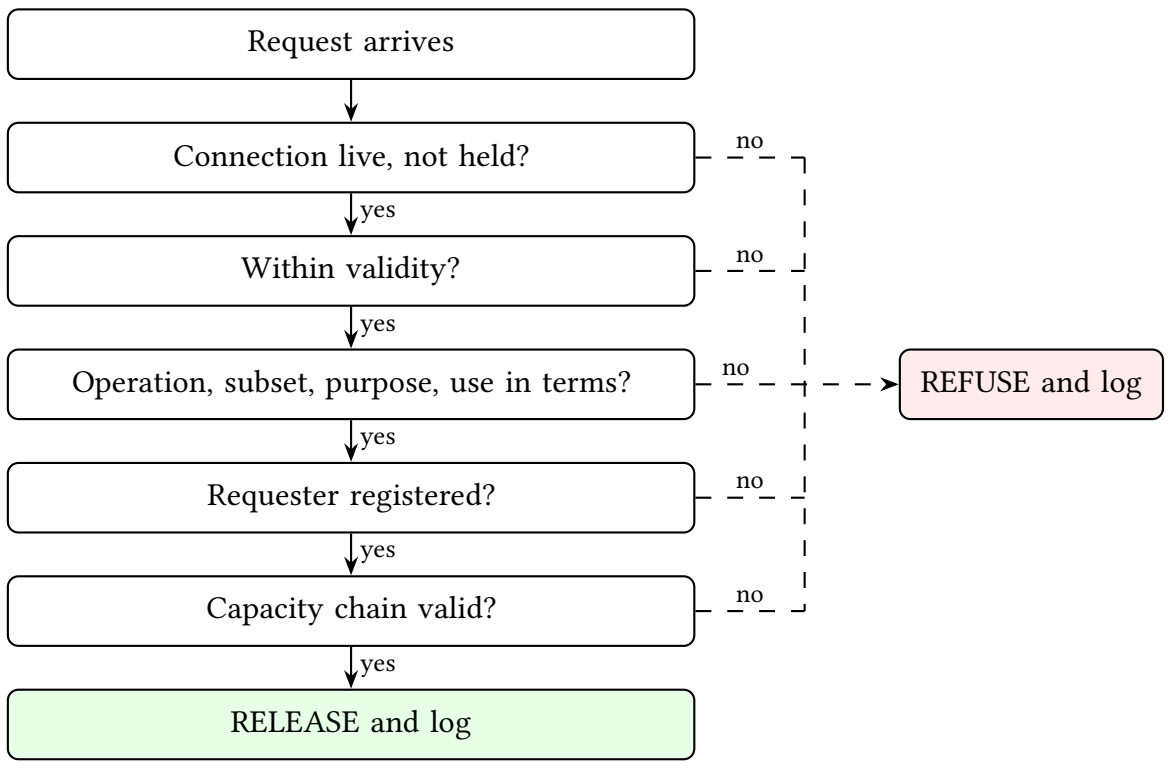

Consent is evaluated by the holder when data is requested, and not only when it is collected. Every request names a connection and an artifact. The Mediation Point checks the connection and its lineage, the requester, the capacity chain and the narrowest terms along that chain. All checks must pass (Figure~\ref{fig:flow}); any failure refuses the request and logs the reason. Because lineage is checked, revoking one connection also blocks requests on views that depend on it.

\subsection{The principal algorithm}
Algorithm~\ref{alg:consent-protocol} states the holder's side of the protocol as seven procedures that follow a connection through its life. \op{Establish} admits a connection; \op{Release} decides each request; \op{Delegate} and \op{Derive} govern onward use; and \op{Withdraw} and \op{CapacityChange} end or suspend it. Its inputs are the connection terms, the connection identifier $q.cid$ and artifact $q.a$ of a request, and the lineage $\mathit{Lin}(\cdot)$, the set of connections an artifact depends on.

\begin{algorithm}[tb]
\caption{Consent protocol at the holder (all decisions logged)}
\label{alg:consent-protocol}
\footnotesize
\begin{algorithmic}[1]
\Procedure{Establish}{$req$}
  \State \textbf{require} all applicable law profiles admit $req$; requester
  \Statex \hspace{\algorithmicindent} registered; signed consent or declared statutory basis
  \State create $c$; live once both parties fulfil their obligations
\EndProcedure
\Procedure{Release}{$q$}
  \State \textbf{require} $q.cid$ and every connection in $\mathit{Lin}(q.a)$ live
  \State \textbf{require} requester registered, capacity chain valid
  \State $t \gets$ narrowest terms on the chain
  \State \textbf{require} $now \in t.validity$ and $q$ within $t$
  \State \Return view $v$; $\mathit{Lin}(v) \gets \mathit{Lin}(q.a) \cup \{q.cid\}$
\EndProcedure
\Procedure{Delegate}{$c, g, t'$}
  \State \textbf{require} $c$ live, $g$ registered, $t'$ no wider than delegator's terms
  \State append signed link $(g, t')$ to the chain of $c$
\EndProcedure
\Procedure{Derive}{$a, S$}
  \State \textbf{require} sources $S$ released, live, same purpose, use permitted
  \State $\mathit{terms}(a) \gets$ narrowest of $S$; $\mathit{Lin}(a) \gets \bigcup_{s \in S} \mathit{Lin}(s)$
\EndProcedure
\Procedure{Withdraw}{$c$}
  \State \textbf{require} requester is entitled to withdraw $c$
  \State revoke $c$ and its delegations; undo operations as X-node permits
  \ForAll{registered $a$ with $c \in \mathit{Lin}(a)$}
    \State apply declared effect: delete, exclude, notify, or none
  \EndFor
\EndProcedure
\Procedure{CapacityChange}{$p$}
  \State hold $p$'s connections until $p$'s new principal affirms or closes them
\EndProcedure
\Statex A failed \textbf{require} means: refuse and log the reason.
\end{algorithmic}
\end{algorithm}

Two invariants connect the procedures. First, terms only narrow: a delegate receives no more than its delegator, and a derived artifact takes the narrowest terms of its sources, so a chain of agents cannot widen what it was given~\cite{macaroons}. Second, lineage only accumulates: each released view records its connection, so a later withdrawal can reach every registered descendant. Cross-border checks and an end-to-end instantiation are given in Algorithm~\ref{alg:consent-flow}, and a compact statement of the onward-use operations in Algorithm~\ref{alg:der} (Appendix~\ref{app:alg}). The appendix flowchart (Figure~\ref{fig:map-protocol}) shows how these fit the layers and lifecycle.

\subsection{Data flows across entities}
Ten types of exchange (eleven named messages, as release and refusal answer one request) carry data and decisions between entities. A requester \emph{publishes} a connection type or terms. The consent manager \emph{establishes} a connection by relaying a signed decision or a declared statutory basis. Each party \emph{fulfils} its obligations. The requester \emph{requests}, and the holder \emph{releases} or \emph{refuses}. A requester \emph{registers} what it derives and \emph{delegates} narrower terms, and either party may \emph{withdraw}. At a capacity change the holder \emph{transitions} connections to held, and the new principal \emph{affirms} or lets them close.

In SaRaDE's student--faculty flow, data travels both ways. The student shares references to documents held in her locker, giving the faculty host a time-bounded view. The faculty host confers an offer letter as an s-node to the student, and a certificate later travels over the same live connection. An onward recipient, such as a recruiting agent, needs its own connection and receives only a subset of fields; a sub-agent needs a signed, narrower delegation. This onward agent flow is specified but not implemented. For agents we propose that a tool call or agent-to-agent message carry a connection reference and a capacity proof as metadata, checked by the holder. We have not implemented these bindings for MCP or A2A~\cite{mcp,a2a}.

\subsection{Law profiles, withdrawal and properties}
Each connection records its basis and the laws that apply, given the principal's jurisdiction and age, the sector and the locations involved. Each law is summarised in a machine-readable profile of what it admits (bases, forms of decision, retention, age rules, transfer), written with legal experts, and a connection is established only if its terms satisfy every applicable profile, so the stricter requirement applies (Appendix~\ref{app:laws}). Withdrawal applies a declared effect to each registered artifact: delete (index entries, caches, per-person adapters), exclude from the next training run and record an obligation to retrain or unlearn~\cite{unlearn}, notify, or none (outputs handed out, outside copies). The protocol does not claim that a trained model forgets.

We aim for four properties: no release outside the terms of a live connection; establishment only within the applicable profiles; no derived artifact, delegation or handoff wider than its source; and a declared effect for every registered descendant of a withdrawn connection. They assume that holders honour mediation, registration is vetted, derivations are registered honestly and profiles are correct, and are not verified formally.

\section{SaRaDE and a Reference Simulation}\label{sec:demo}
\textbf{A demonstration application.} SaRaDE (Student Research and Development Exchange) is a freely usable web application at \url{https://sarade.iiitb.ac.in}. It runs on AnumatiDPI, using the Anumati implementation of X-node. It is an ordinary web application, not an AI agent, and it shows that an application can be built on a protocol. Faculty publish internship postings, each registering a bilateral connection type. Students apply by sharing references to verified documents in their own locker, and faculty confer an offer letter and later a certificate. SaRaDE talks to AnumatiDPI by OAuth~2.0 with PKCE, and the protocol's tokens are encrypted at rest and never reach the browser. No document is copied into SaRaDE. Hosts receive time-bounded read access to a consent-bound view, offer letters stream with a timestamp watermark, either side can withdraw at any stage, and a certificate travels over the same live connection. Screens and call mappings are in Appendices~\ref{app:spec} and~\ref{app:sarade}; demonstration videos and project materials are linked in Appendix~\ref{app:materials}. We have not measured user experience.

\textbf{Reference simulation.} To check the agent-related parts, we wrote a reference simulation of the algorithms with toy law profiles. It is not Anumati and not a user study. In scripted runs it refused a student acting alone under a stricter age rule, a wider delegation, a sub-agent's request outside its narrower terms, a training request with no connection, and requests after validity or withdrawal; it released requests within terms and applied declared effects on withdrawal. Its hash-chained log failed verification after one entry was altered (Appendix~\ref{app:ai}). The simulation does not exercise the cross-border check.

\textbf{Evaluation.} We follow the artificial, formative strategy of Venable et al.~\cite{feds}. Connection, confer, share, withdraw and the ledger exist in AnumatiDPI. Law profiles, use classes, lineage and delegation exist only in the simulation. The evaluation supports expressibility, not effectiveness: no user study has been done, no real agent or model has been run against AnumatiDPI, and scale is unexamined.

\section{Discussion and Conclusion}
\textbf{Why a protocol.} UPI shows that one open protocol, implemented by many apps, can serve very large numbers of people. Consent may benefit from the same arrangement: people choose among consent managers, and any holder, application, model service or agent that follows the protocol can work with any of them. Adoption would need what UPI had: a body that maintains the specification, a registry, conformance testing and a simple public implementation.

\textbf{Fit with the agentic Web.} For architecture, the protocol is a shared interface that could sit alongside MCP and A2A. For governance, profiles and the ledger give accountability across laws. For orchestration, a chain of agents can only narrow its terms. For reasoning, machine-readable terms would let an agent check a step before it acts, which we leave open.

\textbf{Limitations.} The observations rest on published documents that change, and one author coded them. They describe data models, not any system's legal position, and come from one country. Law profiles need legal expertise. The AI mechanisms are exercised only in a simulation with toy profiles, the proposed fields are not yet in AnumatiDPI, the evaluation is formative, and the properties are not verified formally. The protocol cannot see inside a model. Future work is to build the proposed fields, test a real agent, write profiles with legal experts, and test with students and guardians.

\textbf{Conclusion.} Payments reached the masses through a common protocol that many apps share. We have suggested that consent for data sharing could do the same, with many consent managers and one protocol, and shown how X-node can be cast as that protocol, with the layers, messages and algorithms to build applications, agents and model pipelines over it. Its effect on people and on AI systems is untested.

\section{Demonstration and Supporting Materials}\label{app:materials}
The proposed consent management approach is illustrated through conceptual and implementation demonstrations developed around SaRaDE. The supporting materials are:
\begin{itemize}
\item \textbf{Conceptual video:} explanation of the underlying principles and design of the consent management approach.\\
\url{https://drive.google.com/file/d/1yspFtK6PVsIlbrXNcABOMdq6_7QRC497/view}
\item \textbf{SaRaDE concepts:} introduction to the concepts and architecture of the SaRaDE application.\\
\url{https://drive.google.com/file/d/1zOSB2gYrMXpX0fFcJFAMew2cOfG6OnBW/view}
\item \textbf{SaRaDE demonstration:} practical walkthrough of the application's workflows and operations.\\
\url{https://drive.google.com/file/d/1vk_w4dixKMUQkaemyGtHJwi4VA6FPbQ8/view}
\item \textbf{Complete project materials:}\\
\url{https://drive.google.com/drive/folders/1sZ37jDNa9tDy4_TyPmKY34yKDkNHEwHq}
\end{itemize}

\begin{acks}
This research was supported by funding provided by the Ministry of Electronics and Information Technology (MeitY), Government of India, under the P3DX project, for the development of the Consent Management System (CMS) and implementation of the Indian Education Stack. The authors gratefully acknowledge the contributions of the PE students and the developers of the Web Science Lab (WSL), IIIT Bangalore, towards the development and implementation of the system.
\end{acks}

\bibliographystyle{ACM-Reference-Format}
\bibliography{references}

\appendix
\emergencystretch=1.5em
\section{Related Standards and Frameworks}\label{app:related}
OAuth tokens bound an application's access, not what it later does with the data~\cite{rfc6749}. The IAB TCF passes consent choices as a string, with compliance monitored through policy~\cite{tcf}, and consent receipts standardise a record~\cite{kantara}. Open banking mediates financial transfers one hop at a time~\cite{psd2,aa}, and MCP and A2A standardise how agents reach tools and each other~\cite{mcp,a2a}. Contextual integrity~\cite{nissenbaum}, usage control~\cite{ucon} and data spaces~\cite{jarke} supply the lens; UMA, GNAP, Solid and MyData extend delegation and storage~\cite{uma,gnap,solid,mydata}; and India's DEPA, closest in aim, proposes consent artefacts and managers~\cite{depa}. As we read them, none addresses purpose, derivation, several laws and chains of agents together.

\section{Observation Details}\label{app:obs}
\textbf{Method.} We read documentation for DigiLocker, NAD, ABC, APAAR and SWAYAM~\cite{dl,nad,abcdoc,abc,apaar,swayam,orissa,scoi}. DigiLocker is coded from specification v1.12 (September 2023), and ABC from documentation accessed in August 2026. For each flow we asked which X-node operation it most resembles and whether the data model represents \emph{granularity} (a decision point for the particular disclosure), \emph{validity} (a period enforced by the protocol), \emph{purpose} (declared and checked, not only a label) and \emph{withdrawal} (callable, bearing on onward use). Codes: \emph{Yes} (documented as present and enforced), \emph{Partial}, \emph{No} (documented as absent), \emph{n.d.} (no documentation found; absence not inferred).

\textbf{Coding by flow.} DigiLocker share: Partial on all four. DigiLocker issuance, NAD deposit, ABC deposit and SWAYAM enrolment: No on all four. NAD release to verifiers: n.d.\ on all four. ABC transfer and redemption: Partial on granularity, purpose and withdrawal, No on validity. APAAR linkages: No on granularity, validity and purpose, Partial on withdrawal. Table~\ref{tab:obs} gives the eight observations.

\begin{table*}[t]
\footnotesize
\caption{Observations from India's education DPI and what each asks of a protocol.}\label{tab:obs}
\setlength{\tabcolsep}{3pt}
\renewcommand{\arraystretch}{1.15}
\begin{tabular}{@{}R{0.045\textwidth}R{0.32\textwidth}R{0.24\textwidth}R{0.33\textwidth}@{}}
\toprule
 & Observation & Seen in & Asked of a protocol \\
\midrule
O1 & Deposits carry no decision point for the person; control has no evident place to attach. & DigiLocker issuance, NAD, ABC deposits~\cite{dl,nad,abcdoc} & Terms attach to every flow, including deposits: basis, notice, audit. \\
O2 & Purpose is a label, not bound to the token or checked against a vocabulary. & DigiLocker partner API v1.12~\cite{dl} & Purpose and use registered and checked at release. \\
O3 & Withdrawal reaches future access only; nothing ties it to downloaded copies. & DigiLocker token revocation~\cite{dl} & Declared effect per artifact class, followed through lineage. \\
O4 & Linkages are bundled under one form. & APAAR links DigiLocker, ABC, NAD, UDISE+~\cite{apaar} & One connection per linkage, revocable separately. \\
O5 & Capacity is static: a parent's consent persists beyond eighteen. & APAAR~\cite{apaar} & Capacity chain with a majority trigger and a held state. \\
O6 & One coarse consent at account creation, then per-transaction consent not bound to purpose. & ABC~\cite{abcdoc} & Per-flow terms that bind purpose and can be withdrawn alone. \\
O7 & Corrections come through courts as form changes, not data-model features. & Orissa High Court, Dec 2025; Supreme Court, Jul 2026~\cite{orissa,scoi} & Refusal and per-linkage choice built into the messages. \\
O8 & Gaps and statutory flows: no documented controls on release to verifiers; one acceptance of terms for all courses; flows lawful without consent. & NAD release, SWAYAM~\cite{nad,swayam}, statutory deposits & Carry the basis; make statutory flows visible and bounded. \\
\bottomrule
\end{tabular}
\end{table*}

\textbf{Notes.} DigiLocker's sharing channel gives a bounded privilege, the nearest analogue of \op{Share}, and its issuance channel pushes credentials with no student-facing step, like \op{Confer}. APAAR is created with parental consent for school-age students, and linkages are created together. The Orissa High Court (December 2025) directed that the authorities consider amending the model consent form to permit refusal~\cite{orissa}, and the Supreme Court (July 2026) directed nationwide implementation~\cite{scoi}. The DPDP Act defines a Consent Manager as a registered person acting as a single point of contact through an accessible, transparent and interoperable platform~\cite{dpdp}, and the Rules set conditions for registration~\cite{dpdprules}. We take that as given. Our reading is that a common technical protocol for consent managers to interoperate with holders and requesters is a separate matter. This should be checked against the final Rules and later guidance.

\section{Laws and Law Profiles}\label{app:laws}
A law profile is a machine-readable summary of what a law admits for a flow: bases, forms of decision, purposes, retention, capacity and transfer rules. Table~\ref{tab:laws} is illustrative, drawn from public texts, and must be validated by legal review. It is not legal advice, and thresholds change over time.

\begin{table*}[t]
\footnotesize
\caption{Elements that law profiles would carry, for several regimes.}\label{tab:laws}
\setlength{\tabcolsep}{3pt}
\renewcommand{\arraystretch}{1.15}
\begin{tabular}{@{}R{0.13\textwidth}R{0.232\textwidth}R{0.175\textwidth}R{0.215\textwidth}R{0.175\textwidth}@{}}
\toprule
Regime & Basis model & Withdrawal or objection & Children & Transfer \\
\midrule
GDPR~\cite{gdpr} & Several lawful bases; consent (opt-in) is one & Consent withdrawable; rights to object and erase & Consent age 13 to 16 set by member state; parental authorisation below & Dedicated rules (Chapter V) \\
DPDP Act~\cite{dpdp} & Consent and listed legitimate uses & Consent may be withdrawn & Under 18: verifiable parental consent & Allowed except to countries restricted by notification \\
CCPA, CPRA~\cite{ccpa} & Notice and opt-out for sale or sharing; limits on sensitive data & Opt-out; right to delete & Opt-in for sale or sharing under 16 (parental consent under 13) & Contract terms with service providers and third parties \\
LGPD~\cite{lgpd} & Several bases, including consent & Consent revocable & Best-interest rule; specific parental consent & Conditions for international transfer \\
PIPL~\cite{pipl} & Consent and other bases; separate consent for specified activities & Right to withdraw consent & Under 14: sensitive; parental consent & Conditions, with separate consent \\
FERPA~\cite{ferpa} & Prior written consent, listed exceptions & Access and correction rights & Rights pass from parent to student at 18 or on entering postsecondary study & -- \\
\bottomrule
\end{tabular}
\end{table*}

AI-specific regulation, such as the EU AI Act~\cite{aiact}, adds obligations by risk class, including data governance for the training data of high-risk systems, and could also be summarised as a profile.

\textbf{Example (illustrative).} A seventeen-year-old in the European Union shares a transcript with a university in India, so the GDPR and the DPDP Act both apply. The basis must be admissible under both. The student may count as an adult under some member states' GDPR thresholds but is a child under the DPDP Act's threshold of eighteen, so the stricter rule applies: a guardian capacity until eighteen, then held and affirmed by the student. If no basis is admissible under both profiles, no connection is established.

\section{Specification Details}\label{app:spec}
\textbf{Connection type.} The listing shows SaRaDE's connection type for an internship posting, with proposed fields starred. It makes the two directions of obligation explicit: the student owes three shared documents, and the faculty host owes a conferred offer letter.

\noindent\begin{minipage}{\linewidth}
\begin{small}
\begin{verbatim}
connection_type: internship-posting
  validity: posting end date
  guest_to_host:                  # student owes
    - {artifact: resume,     op: share}
    - {artifact: id_proof,   op: share}
    - {artifact: transcript, op: share}
  host_to_guest:                  # faculty owes
    - {artifact: offer_letter, op: confer}
  can_share_more_data: true
  purpose*: internship-screening  # proposed
  use_class*: retrieve            # proposed
  laws*: [DPDP]                   # proposed
\end{verbatim}
\end{small}
\end{minipage}
\par\medskip

\textbf{Messages and their realisation.} Table~\ref{tab:msg} gives the messages and the calls with which SaRaDE on AnumatiDPI realises them, as shown in the implementation.

\begin{table*}[t]
\footnotesize
\caption{Protocol messages and the calls that realise them in SaRaDE on AnumatiDPI (as shown in the implementation). -- means not in the current implementation.}\label{tab:msg}
\setlength{\tabcolsep}{3pt}
\renewcommand{\arraystretch}{1.2}
\begin{tabular}{@{}R{0.16\textwidth}R{0.30\textwidth}R{0.50\textwidth}@{}}
\toprule
Message & Meaning & Call in SaRaDE on AnumatiDPI \\
\midrule
Link identity and locker & Authenticate; delegated token, no credentials seen & \ep{GET}{/api/anumati/oauth/start}, \ep{GET}{/oauth/authorize/}, \ep{POST}{/api/oauth/token/}, \ep{GET}{/api/locker/get-user/}, \ep{GET}{/api/anumati/lockers} \\
\emph{Publish} & Register a bilateral connection type from a template & \ep{GET}{/api/globalTemplate/get-connection-terms-for-global-template/}, \ep{POST}{/api/connectionType/create-connection-type-and-terms/} \\
\emph{Establish} & Create connection; i-nodes become consent-bound v-nodes & \ep{GET}{/api/resource/get-all-xnodes-for-locker/}, \ep{POST}{/connection/create} \\
\emph{Fulfil} (confer) & Host confers offer letter (s-node); obligations fulfilled; live & \ep{POST}{/api/sharing/initiate/} (\texttt{share\_Type=confer}), \ep{GET}{/api/connection/show_terms_reverse/}, \ep{POST}{/api/connection/update_connection_terms/} \\
\emph{Request}, \emph{release} & Read through the holder; watermarked stream & \ep{GET}{/api/anumati/resource/stream/{xnodeId}} \\
More data on a live connection & Certificate over the same live connection & \ep{POST}{/api/sharing/initiate/}, \ep{POST}{/api/connection/update-extra-data/} \\
\emph{Withdraw} & Student revokes consent; host closes the connection & \ep{POST}{/api/sharing/revoke-consent/}, \ep{POST}{/connection/close-host} \\
Ledger and lineage & Artefacts sent and received; data-flow lineage & \ep{GET}{/api/dashboard/consent-artifacts/}, \path{.../received-consent-artifacts/}, \path{.../data-flow/} \\
\emph{Register}, \emph{delegate}, \emph{transition}, \emph{affirm} & Derivation, delegation, capacity change, affirmation & -- (specified; exercised in the simulation only) \\
\bottomrule
\end{tabular}
\end{table*}

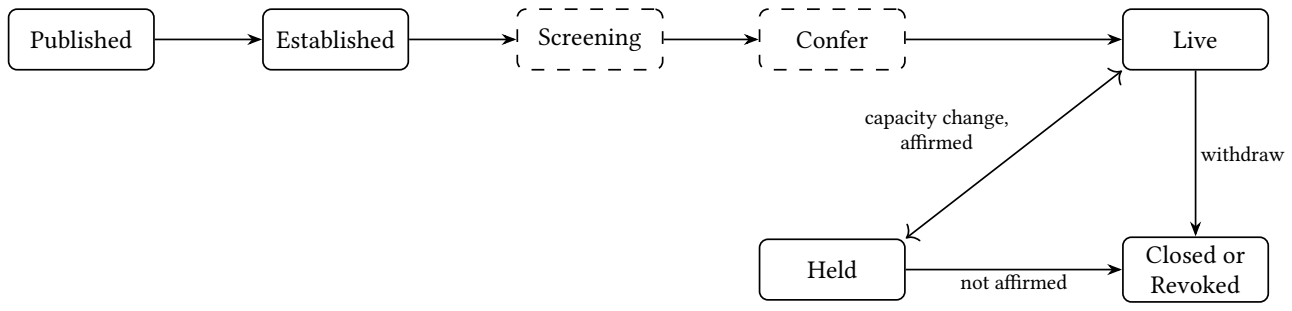
\begin{figure}[t]
\centering
\resizebox{\linewidth}{!}{%
\begin{tikzpicture}[
 st/.style={draw,rounded corners=2pt,minimum width=1.2cm,minimum height=0.5cm,font=\scriptsize,align=center,inner sep=2pt},
 ar/.style={-{Stealth[length=3.5pt]},thin},
 lb/.style={font=\tiny,inner sep=1pt,align=center}]
\node[st] (P) at (0,0) {Published};
\node[st] (E) at (2.1,0) {Established};
\node[st,dashed] (S) at (4.2,0) {Screening};
\node[st,dashed] (C) at (6.2,0) {Confer};
\node[st] (L) at (9.2,0) {Live};
\node[st] (H) at (6.2,-1.9) {Held};
\node[st] (X) at (9.2,-1.9) {Closed or\\Revoked};
\draw[ar] (P)--(E); \draw[ar] (E)--(S); \draw[ar] (S)--(C); \draw[ar] (C)--(L);
\draw[ar] (L)--node[lb,right]{withdraw}(X);
\draw[ar,<->] (L.south west)--node[lb,above left]{capacity change,\\affirmed}(H.north east);
\draw[ar] (H.east)--node[lb,below]{not affirmed}(X.west);
\end{tikzpicture}}
\caption{Connection lifecycle. Dashed boxes are application workflow states (SaRaDE) inside protocol states. Withdrawal is possible at any stage. A held connection returns to live if the new principal affirms it.}\label{fig:life}
\Description{Published, Established, Screening, Confer, Live in sequence; Live moves to Held on capacity change and to Closed or Revoked on withdrawal.}
\end{figure}

\textbf{Connection lifecycle.} Figure~\ref{fig:life} overlays SaRaDE's workflow states on the protocol states. The distinction matters because screening and conferral are application steps: the protocol sees an established connection until both sides have fulfilled their obligations.

\section{Supporting Algorithms}\label{app:alg}
\subsection{End-to-end consent flow}
Algorithm~\ref{alg:consent-flow} instantiates the protocol for a student $s$, a university $u$ and a recruiting agent $g$. It refines Algorithm~\ref{alg:consent-protocol} in three ways: artifacts are typed x-nodes with a deontic map stating which operations are permitted ($\mathsf{P}$) or forbidden ($\mathsf{F}$); laws $\Lambda$ travel with the data and are checked by \op{XBorder} at each movement between jurisdictions; and obligations $\Omega(c)$ determine when a connection is live. Part~I defines the notation and the cross-border check, then establishes the connection, shares the student's document with the university, and confers the transcript on the student. Part~II takes the conferred transcript onward to the agent, then releases, delegates, derives and withdraws.

\addtocounter{algorithm}{0}
\begin{algorithm*}[t]
\caption{Consent flow: student $s$, university $u$, recruiting agent $g$}
\label{alg:consent-flow}
\providecommand{\req}{\State \textbf{require} }
\providecommand{\ind}{\Statex \hspace{\algorithmicindent}}
\begin{minipage}[t]{0.49\textwidth}\scriptsize
\begin{algorithmic}[1]
\Statex $x=\langle \mathit{type}, po, co, ptr, V, \rho, \delta\rangle$: x-node, type $\mathtt{i,s,v}$, primary
\Statex and current owner, pointer, validity, purpose, deontic map
\Statex $\delta:\mathit{Op}\to\{\mathsf{P},\mathsf{F}\}$ (default $\mathsf{F}$). $\Omega(c)$: obligations on $c$.
\Statex $\mathit{locked}(x) \Leftrightarrow po \neq co$. A failed \textbf{require} refuses and logs.

\Statex $\mathit{loc}(a)$: jurisdiction where $a$ processes data; $\Lambda(x)$: laws
\Statex that travel with $x$ (never removed downstream).
\Procedure{XBorder}{$x, a, b$} \Comment{data $x$ moves from $a$ to $b$}
  \If{$\mathit{loc}(a) = \mathit{loc}(b)$} \Return \EndIf
  \ForAll{$L \in \Lambda(x)$}
    \If{$L =$ GDPR}
      \req $\mathit{adequate}(\mathit{loc}(b))$ (Art.~45) \textbf{or} safeguards
      \ind such as SCCs, BCRs (Art.~46) \textbf{or} a derogation
      \ind (Art.~49, e.g.\ explicit consent after risk notice)
    \ElsIf{$L =$ DPDP}
      \req $\mathit{loc}(b) \notin \mathit{Restricted}_{\mathrm{IN}}$ (s.~16) and no stricter
      \ind Indian sectoral law bars the transfer
    \Else
      \req $\mathit{profile}(L)$ permits $\mathit{loc}(a) \to \mathit{loc}(b)$
    \EndIf
  \EndFor
  \State log $(x, \mathit{loc}(a), \mathit{loc}(b), \text{mechanism per } L, now)$
\EndProcedure

\Statex \textbf{Phase 1: Establish, and share $s \to u$}
\Procedure{Establish}{$\tau, s, u$}
  \req $\forall L \in \mathit{Laws}(s,u,\tau): \mathit{profile}(L) \models \tau$
  \req signature of $s$ (guardian if $s$ is a minor under any $L$),
  \ind or a declared statutory basis
  \State create $c$ from $\tau$; $\sigma(c) \gets$ established
  \State $\Lambda(c) \gets \mathit{Laws}(s,u,\tau)$
\EndProcedure
\Procedure{Share}{$c, x, \theta$} \Comment{e.g.\ $x$: id proof of $s$}
  \req $co(x)=s$, $\delta_x(\textsf{share})=\mathsf{P}$, $\theta \sqsubseteq \mathit{terms}(c)$
  \State $\Lambda(x) \gets \Lambda(x) \cup \Lambda(c)$; \Call{XBorder}{$x, s, u$}
  \State $v \gets \langle \mathtt{v}, \bot, u, \&x, \theta.V, \theta.\rho, \theta.\delta \sqcap \delta_x\rangle$
  \State $\mathit{Lin}(v) \gets \mathit{Lin}(x) \cup \{c\}$; mark $s$'s obligation in $\Omega(c)$ met
  \State \Return $v$
\EndProcedure

\Statex \textbf{Phase 2: Confer $u \to s$; deontics fixed here}
\Procedure{Confer}{$c, i$} \Comment{$i$: transcript i-node}
  \req $po(i)=co(i)=u$, $\neg \mathit{locked}(i)$, $\Omega(c)$ of $s$ met
  \State $\Lambda(i) \gets \Lambda(i) \cup \Lambda(c)$; \Call{XBorder}{$i, u, s$}
  \State $\delta_t[\textsf{share}, \textsf{subset}, \textsf{download}, \textsf{collateral}] \gets \mathsf{P}$
  \State $\delta_t[\textsf{transfer}, \textsf{confer}, \textsf{modify}] \gets \mathsf{F}$
  \State $t \gets \langle \mathtt{s}, s, s, \&i, \infty, \rho(c), \delta_t\rangle$ \Comment{s-node, read-only}
  \State $co(i) \gets s$ \Comment{locks $i$: no second conferment}
  \State add $t$ to $\mathit{shadows}(i)$; $\Omega(u) \gets \{$notify $s$ on update of $i\}$
  \State $\sigma(c) \gets$ live once all of $\Omega(c)$ is met
  \State \Return $t$ \Comment{$t$ outlives closure of $c$}
\EndProcedure
\Procedure{Revert}{$t$} \Comment{by $u$, also after $c$ closes}
  \req caller is $po(\mathit{origin}(t))$
  \State delete $t$; $co(i) \gets u$; \Call{Cascade}{$t$}
\EndProcedure
\algstore{flow}
\end{algorithmic}
\end{minipage}\hfill
\begin{minipage}[t]{0.49\textwidth}\scriptsize
\begin{algorithmic}[1]
\algrestore{flow}
\Statex \textbf{Phase 3: Share $s \to g$, release, delegate, derive}
\Procedure{Grant}{$c_g, t, F$} \Comment{$F$: fields of $t$; $c_g$ live}
  \req $\delta_t(\textsf{share})=\mathsf{P}$, $\delta_t(\textsf{subset})=\mathsf{P}$, $g$ registered
  \State $\Lambda(t) \gets \Lambda(t) \cup \Lambda(c_g)$; \Call{XBorder}{$t|_F, s, g$}
  \State $\delta_v[\textsf{read}, \textsf{delegate}] \gets \mathsf{P}$
  \State $\delta_v[\textsf{share}, \textsf{transfer}, \textsf{download}, \textsf{train}] \gets \mathsf{F}$
  \State $v \gets \langle \mathtt{v}, \bot, g, \&t|_F, V_g, \textsf{screening}, \delta_v\rangle$
  \State $\Lambda(v) \gets \Lambda(t)$
  \State $\mathit{Lin}(v) \gets \{c_g\}$; $\Omega(g) \gets \{$delete derived data at $V_g\}$
  \State \Return $v$
\EndProcedure
\Procedure{Release}{$a, v, op, F', \rho', \eta$} \Comment{$\eta$: use class}
  \req $\forall d \in \mathit{Lin}(v): \sigma(d)=$ live
  \req $a$ is registered for $(\rho',\eta)$ and on the chain of $v$
  \State $\theta \gets$ meet of all terms on the chain up to $a$
  \req $now \le \theta.V$, $F' \subseteq \theta.F$, $\rho'=\theta.\rho$, $\eta \in \theta.U$
  \req $\theta.\delta(op)=\mathsf{P}$
  \State \Call{XBorder}{$v, \mathit{holder}(v), a$} \Comment{checked at each release}
  \State \Return stream of $\mathit{ptr}(v)|_{F'}$ \Comment{log $(a, op, F', \rho', now)$}
\EndProcedure
\Procedure{Delegate}{$v, g, g', \theta'$} \Comment{$g'$: sub-agent}
  \req $\theta_g.\delta(\textsf{delegate})=\mathsf{P}$, $\theta' \sqsubseteq \theta_g$, $g'$ registered
  \State \Call{XBorder}{$v, g, g'$}
  \State append $(g, g', \theta')$, signed by $g$, to the chain of $v$
\EndProcedure
\Procedure{Derive}{$a, y, S$} \Comment{$y$: embedding, ranking}
  \req each $z \in S$ was released to $a$; all share one $\rho$
  \State $\mathit{terms}(y) \gets \mathop{\sqcap}_{z\in S} \mathit{terms}(z)$; $\mathit{Lin}(y) \gets \bigcup_{z\in S} \mathit{Lin}(z)$
  \State $\Lambda(y) \gets \bigcup_{z\in S} \Lambda(z)$
\EndProcedure

\Statex \textbf{Phase 4: Withdraw}
\Procedure{Withdraw}{$c_g$} \Comment{by $s$ or guardian}
  \State $\sigma(c_g) \gets$ revoked; delete its v-nodes and delegations
  \State \Call{Cascade}{$c_g$}
\EndProcedure
\Procedure{Cascade}{$r$}
  \ForAll{registered $y$ with $r \in \mathit{Lin}(y)$, or pointing to or}
    \Statex \hspace{\algorithmicindent} derived from $r$ (transitively)
    \State apply $\mathit{effect}(y)$: delete, exclude, notify, or none
  \EndFor
\EndProcedure
\end{algorithmic}
\end{minipage}
\end{algorithm*}

In Algorithm~\ref{alg:consent-flow}, Part~I (left column) leaves the student holding a read-only s-node of the transcript. The university remains its primary owner and can \op{Revert} it, and the source i-node is locked against a second conferment. The s-node outlives closure of the connection that delivered it.

The agent never receives the s-node itself, only a v-node over the selected fields, with sharing, transfer, download and training forbidden. Each release re-evaluates lineage, registration, terms and transfer rules, so withdrawal takes effect at the next request, and \op{Cascade} then applies the declared effect to registered descendants. The \op{XBorder} branches encode illustrative readings of the GDPR and DPDP Act transfer rules and require the legal review noted in Appendix~\ref{app:laws}.

\subsection{Derivation, delegation and withdrawal}
Algorithm~\ref{alg:der} isolates the three operations that matter most for agents and model pipelines, in the form closest to the reference simulation. \op{Derive} combines the terms of several sources, \op{Delegate} checks narrowing against the last link of a chain, and \op{Withdraw} closes a connection together with every link below it.

\begin{algorithm}[t]
\caption{Derive, delegate and withdraw}\label{alg:der}
\footnotesize
\begin{algorithmic}[1]
\Procedure{Derive}{$a,\mathit{sources}$}
 \State require same purpose across $\mathit{sources}$; $\mathit{terms}(a) \gets$ narrowest of $\mathit{sources}$ (minimum validity, intersection of subsets)
 \State record $\mathit{lineage}(a) \gets \mathit{sources}$
\EndProcedure
\Procedure{Delegate}{$c,g,t$}
 \If{$t$ not narrower than terms of the last link of $c$} \State \Return refuse \EndIf
 \State append signed link ($g,t$); log
\EndProcedure
\Procedure{Withdraw}{$c$}
 \State close $c$ and every link below it
 \For{each artifact $a$ with $c$ in $\mathit{lineage}(a)$} \State apply $\mathit{effect}(\mathit{class}(a))$ and log \EndFor
\EndProcedure
\end{algorithmic}
\end{algorithm}

Narrowing is defined here as minimum validity and intersection of subsets, among artifacts with the same purpose. Refusal in \op{Delegate} is logged by the general rule that all decisions are logged, and the effect applied by \op{Withdraw} depends on the artifact's class (Table~\ref{tab:ai}).

\section{Protocol Flowchart}\label{app:flow}
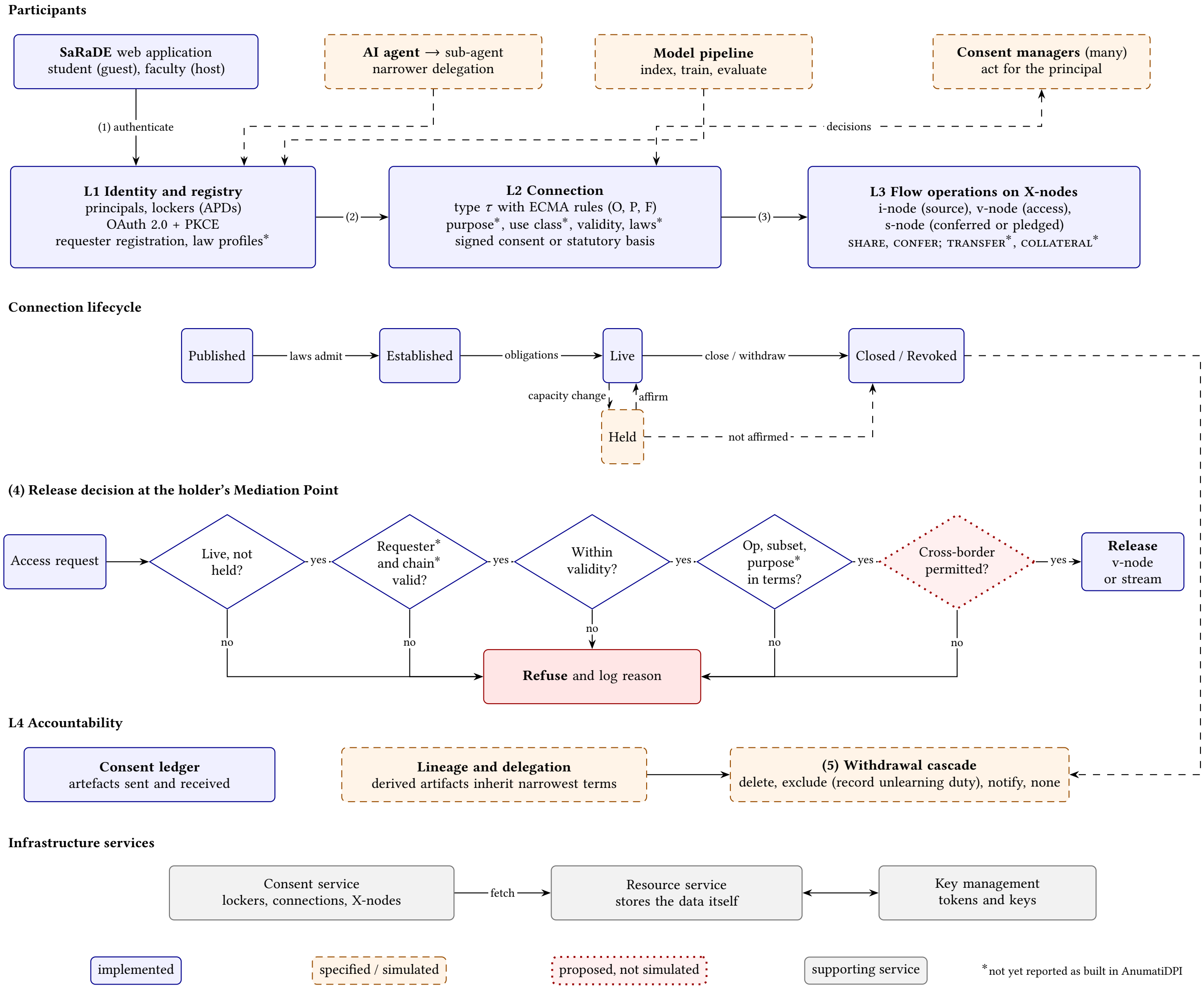
\begin{figure*}[t]
\centering
\resizebox{\textwidth}{!}{%
\begin{tikzpicture}[
  font=\scriptsize, >={Stealth[length=4pt]},
  box/.style={draw=blue!55!black, fill=blue!6, rounded corners=2pt, align=center, minimum height=8mm, inner sep=3pt},
  impl/.style={box},
  spec/.style={box, densely dashed, fill=orange!9, draw=orange!60!black},
  new/.style={box, dotted, thick, fill=red!6, draw=red!60!black},
  infra/.style={box, fill=black!5, draw=black!55},
  dec/.style={diamond, aspect=1.7, draw=blue!55!black, fill=white, align=center, inner sep=0pt, minimum width=23mm, minimum height=14mm},
  lab/.style={font=\tiny, fill=white, inner sep=1pt},
  head/.style={font=\scriptsize\bfseries, anchor=west}]

\node[head] at (0,12.75) {Participants};
\node[impl, text width=34mm] (app) at (2,12) {\textbf{SaRaDE} web application\\student (guest), faculty (host)};
\node[spec, text width=30mm] (agent) at (6.4,12) {\textbf{AI agent} $\to$ sub-agent\\narrower delegation};
\node[spec, text width=30mm] (model) at (10.4,12) {\textbf{Model pipeline}\\index, train, evaluate};
\node[spec, text width=30mm] (cm) at (15.4,12) {\textbf{Consent managers} (many)\\act for the principal};

\node[impl, text width=43mm, minimum height=15mm] (l1) at (2.4,9.7) {\textbf{L1 Identity and registry}\\principals, lockers (APDs)\\OAuth 2.0 + PKCE\\requester registration, law profiles$^{\ast}$};
\node[impl, text width=47mm, minimum height=15mm] (l2) at (8.2,9.7) {\textbf{L2 Connection}\\type $\tau$ with ECMA rules (O, P, F)\\purpose$^{\ast}$, use class$^{\ast}$, validity, laws$^{\ast}$\\signed consent or statutory basis};
\node[impl, text width=47mm, minimum height=15mm] (l3) at (14.4,9.7) {\textbf{L3 Flow operations on X-nodes}\\i-node (source), v-node (access),\\s-node (conferred or pledged)\\\textsc{share}, \textsc{confer}; \textsc{transfer}$^{\ast}$, \textsc{collateral}$^{\ast}$};

\draw[->] (app.south) -- node[lab]{(1) authenticate} (app.south|-l1.north);
\draw[->, dashed] (agent.south) -- ++(0,-0.55) -| ([xshift=12mm]l1.north);
\draw[->, dashed] (model.south) -- ++(0,-0.75) -| ([xshift=18mm]l1.north);
\draw[<->, dashed] (cm.south) -- ++(0,-0.55) -| node[lab,pos=0.25]{decisions} ([xshift=15mm]l2.north);
\draw[->] (l1) -- node[lab]{(2)} (l2);
\draw[->] (l2) -- node[lab]{(3)} (l3);

\node[head] at (0,8.35) {Connection lifecycle};
\node[impl] (pub) at (3.2,7.65) {Published};
\node[impl] (est) at (6.2,7.65) {Established};
\node[impl] (live) at (9.2,7.65) {Live};
\node[impl] (end) at (13.4,7.65) {Closed / Revoked};
\node[spec] (held) at (9.2,6.45) {Held};
\draw[->] (pub) -- node[lab]{laws admit} (est);
\draw[->] (est) -- node[lab]{obligations} (live);
\draw[->] (live) -- node[lab]{close / withdraw} (end);
\draw[->, dashed] ([xshift=-2mm]live.south) -- node[lab,left]{capacity change} ([xshift=-2mm]held.north);
\draw[->, dashed] ([xshift=2mm]held.north) -- node[lab,right]{affirm} ([xshift=2mm]live.south);
\draw[->, dashed] (held.east) -| node[lab,pos=0.25]{not affirmed} ([xshift=-5mm]end.south);

\node[head] at (0,5.65) {(4) Release decision at the holder's Mediation Point};
\node[impl, text width=13mm] (req) at (0.8,4.6) {Access request};
\node[dec] (d1) at (3.35,4.6) {Live, not\\held?};
\node[dec] (d2) at (6.05,4.6) {Requester$^{\ast}$\\and chain$^{\ast}$\\valid?};
\node[dec] (d3) at (8.75,4.6) {Within\\validity?};
\node[dec] (d4) at (11.45,4.6) {Op, subset,\\purpose$^{\ast}$\\in terms?};
\node[dec, dotted, thick, draw=red!60!black, fill=red!6] (d5) at (14.15,4.6) {Cross-border\\permitted?};
\node[impl, text width=13mm] (rel) at (16.75,4.6) {\textbf{Release} v-node\\or stream};
\draw[->] (req) -- (d1);
\foreach \a/\b in {d1/d2,d2/d3,d3/d4,d4/d5,d5/rel} \draw[->] (\a) -- node[lab]{yes} (\b);
\node[impl, text width=30mm, fill=red!10, draw=red!60!black] (ref) at (8.75,2.9) {\textbf{Refuse} and log reason};
\foreach \d in {d1,d2,d4,d5} \draw[->] (\d.south) |- node[lab,pos=0.25]{no} (ref);
\draw[->] (d3.south) -- node[lab]{no} (ref);

\node[head] at (0,2.2) {L4 Accountability};
\node[impl, text width=35mm] (led) at (2.2,1.45) {\textbf{Consent ledger}\\artefacts sent and received};
\node[spec, text width=43mm] (lin) at (7.3,1.45) {\textbf{Lineage and delegation}\\derived artifacts inherit narrowest terms};
\node[spec, text width=48mm] (eff) at (13.3,1.45) {\textbf{(5) Withdrawal cascade}\\delete, exclude (record unlearning duty), notify, none};
\draw[->] (lin) -- (eff);
\draw[->, dashed] (end.east) -- (17.75,7.65) |- (eff.east);

\node[head] at (0,0.45) {Infrastructure services};
\node[infra, text width=40mm] (cs) at (4.6,-0.3) {Consent service\\lockers, connections, X-nodes};
\node[infra, text width=35mm] (rs) at (10,-0.3) {Resource service\\stores the data itself};
\node[infra, text width=30mm] (km) at (14.6,-0.3) {Key management\\tokens and keys};
\draw[->] (cs) -- node[lab]{fetch} (rs);
\draw[<->] (rs) -- (km);

\node[impl, minimum height=4mm] at (2.0,-1.45) {implemented};
\node[spec, minimum height=4mm] at (5.6,-1.45) {specified / simulated};
\node[new, minimum height=4mm] at (9.3,-1.45) {proposed, not simulated};
\node[infra, minimum height=4mm] at (12.8,-1.45) {supporting service};
\node[font=\tiny, anchor=west] at (14.4,-1.45) {$^{\ast}$not yet reported as built in AnumatiDPI};
\end{tikzpicture}}
\caption{The protocol end to end: participants, layers L1--L3, connection lifecycle, release decision at the Mediation Point, accountability layer L4 and infrastructure services.}\label{fig:map-protocol}
\Description{Flowchart of participants, identity, connection and flow layers, the connection lifecycle, a chain of release checks including a proposed cross-border check, lineage and withdrawal cascade, and supporting services.}
\end{figure*}

Figure~\ref{fig:map-protocol} brings the components together. Numbers (1) to (5) follow a request from authentication, through connection and flow operations, to the release decision and the withdrawal cascade. Line and fill styles separate what is implemented, what is specified or simulated, and what is proposed only.

\section{Building over the Protocol}\label{app:build}
Table~\ref{tab:build} shows what each builder implements. The division of labour is the same for all: the application or agent owns its workflow, and the protocol owns identity, custody, consent and provenance.

\begin{table}[t]
\footnotesize
\caption{What each kind of builder implements over the protocol.}\label{tab:build}
\setlength{\tabcolsep}{2.5pt}
\renewcommand{\arraystretch}{1.15}
\begin{tabular}{@{}R{0.18\linewidth}R{0.54\linewidth}R{0.22\linewidth}@{}}
\toprule
Builder & Implements & Example \\
\midrule
Holder & Locker with a Mediation Point (Alg.~\ref{alg:consent-protocol}); log; withdrawal effect handlers. & AnumatiDPI locker \\
Consent manager & Publishes, establishes, withdraws and affirms for the person; shows the ledger. & Any registered manager \\
Web application & Registers connection types; creates connections; holds references; tokens server-side. & SaRaDE \\
AI agent & Protocol client: attaches connection reference and proof; delegates narrower; registers outputs. & Assistant, sub-agent \\
Model pipeline & Ingests only through release; registers artifacts with lineage; honours exclusion. & Index or training job \\
\bottomrule
\end{tabular}
\end{table}

\section{AI Agents and Models in the Protocol}\label{app:ai}
A model service, an agent and a multi-agent system are requesters, and what they produce is derived artifacts. Everything in this section is specified and not implemented in AnumatiDPI. Table~\ref{tab:ai} relates each kind of use to its derived artifacts and withdrawal effect.

\begin{table*}[htbp]
\footnotesize
\caption{Kinds of AI system, use classes, derived artifacts and withdrawal effects.}\label{tab:ai}
\setlength{\tabcolsep}{3pt}
\renewcommand{\arraystretch}{1.15}
\begin{tabular}{@{}R{0.23\textwidth}R{0.11\textwidth}R{0.20\textwidth}R{0.41\textwidth}@{}}
\toprule
AI system or use & Use class & Derived artifacts & Effect of withdrawal \\
\midrule
Foundation or fine-tuned model training & train, fine-tune & Weights, checkpoints, adapters & Exclude from later runs; record an obligation to retrain or unlearn~\cite{unlearn}. Weak for existing weights; memorisation is a known risk~\cite{carlini}. A per-person adapter can be deleted. \\
Retrieval-augmented system~\cite{lewis} & retrieve, index & Embeddings, index entries, cached passages & Delete by lineage; strong if the index is held by a registered requester. \\
Federated or on-device learning~\cite{mcmahan} & federate & Model updates, aggregated weights & Exclude the update from future rounds; weak for already aggregated weights. \\
Agent or multi-agent system & act, hand off & Tool-call results, memory entries, summaries & Delegation closes and later requests are refused; memory deleted by lineage; each handoff narrower than its source; actions already taken are outside the protocol. \\
\bottomrule
\end{tabular}
\end{table*}

\textbf{Worked example: output of the reference simulation.} The simulation executes the algorithms with toy law profiles (invented parameters) for the GDPR and DPDP Act, a student aged 17, a transcript connection for the purpose ``advising'' and use class retrieve, and three registered requesters (an assistant, a scheduler sub-agent and a model trainer). It checks the specification's consistency and is not evidence about real systems. The script is in the supplementary package, and Table~\ref{tab:sim} lists its steps.

\begin{table}[H]
\footnotesize
\caption{Reference simulation: steps and outcomes.}\label{tab:sim}
\renewcommand{\arraystretch}{1.1}
\begin{tabular}{@{}R{0.55\linewidth}R{0.40\linewidth}@{}}
\toprule
Step & Outcome \\
\midrule
Student alone / guardian, 200 days / guardian, 7 days & Refused (age) / refused (limit) / established \\
Delegation: narrower / wider subset & Accepted / refused \\
Assistant: transcript, day 1 / day 9 & Released / refused \\
Scheduler: availability / transcript & Released / refused \\
Trainer requests with use class train & Refused \\
Summary and index entry registered & Terms inherited (7 days) \\
Withdrawal & Index entry deleted; summary notified \\
Request after withdrawal & Refused \\
Log: 12 entries; one altered & Chain valid; then invalid \\
\bottomrule
\end{tabular}
\end{table}

\textbf{Threats and the position of the protocol.} Requests outside the registered purpose or use class, or after validity or close, are refused and logged. An agent cannot hand data on with wider terms. An agent manipulated into requesting more than its task, for example by injected instructions, is refused if the request is outside its terms. Misuse within its terms is not prevented, so terms should be as narrow as the task allows. Misuse by a registered requester after a lawful release, a holder that ignores mediation, training without a connection, an unregistered derivation, a model that memorises withdrawn data~\cite{carlini}, and copies by photograph or export are outside what the protocol can detect, and rest on vetting, audit and law. The result is only as sound as the profiles, which need legal review and versioning.

\section{SaRaDE Screens and Flow}\label{app:sarade}
\begin{figure*}[t]
\centering
\begin{minipage}[t]{0.24\textwidth}\centering
\includegraphics[width=\linewidth,height=0.17\textheight,keepaspectratio]{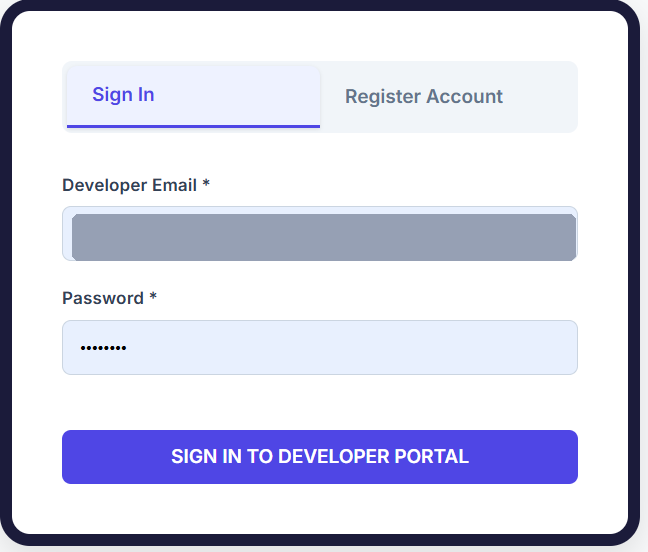}\\[2pt]{\footnotesize (a) Developer portal sign-in}\end{minipage}\hfill\begin{minipage}[t]{0.24\textwidth}\centering
\includegraphics[width=\linewidth,height=0.17\textheight,keepaspectratio]{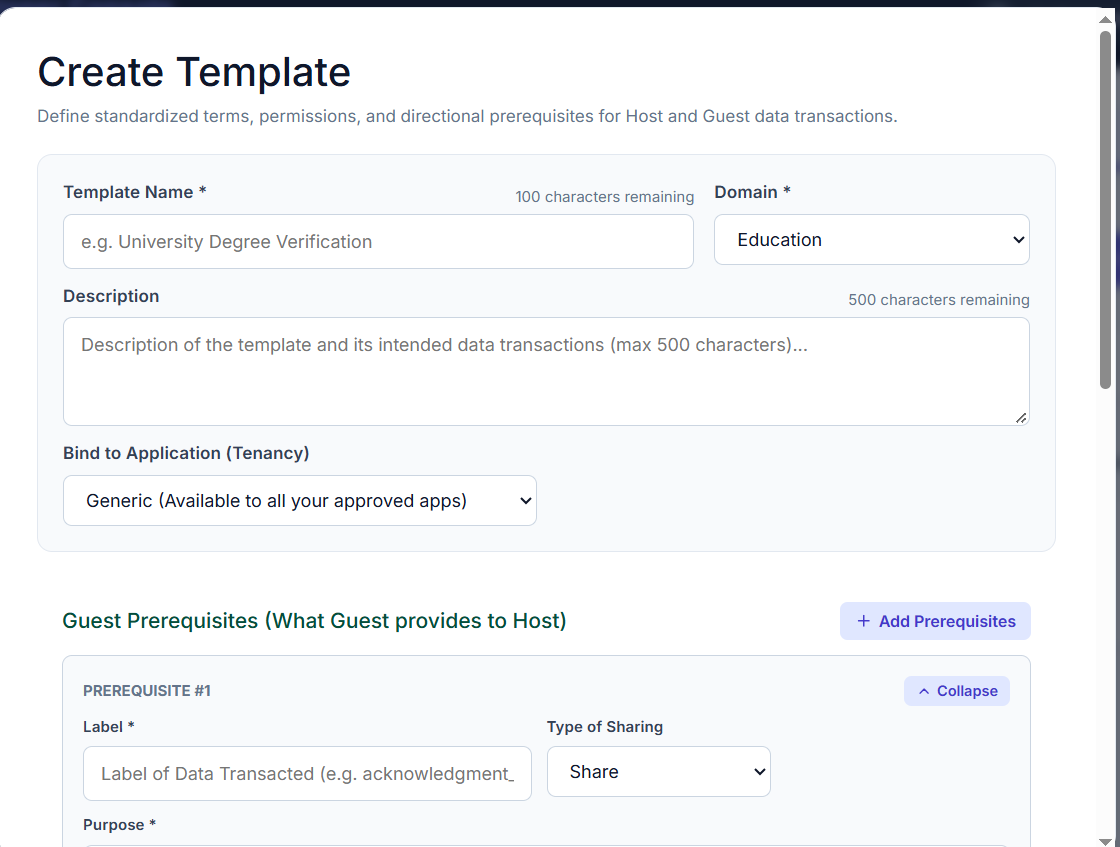}\\[2pt]{\footnotesize (b) Template creation}\end{minipage}\hfill
\begin{minipage}[t]{0.24\textwidth}\centering
\includegraphics[width=\linewidth,height=0.17\textheight,keepaspectratio]{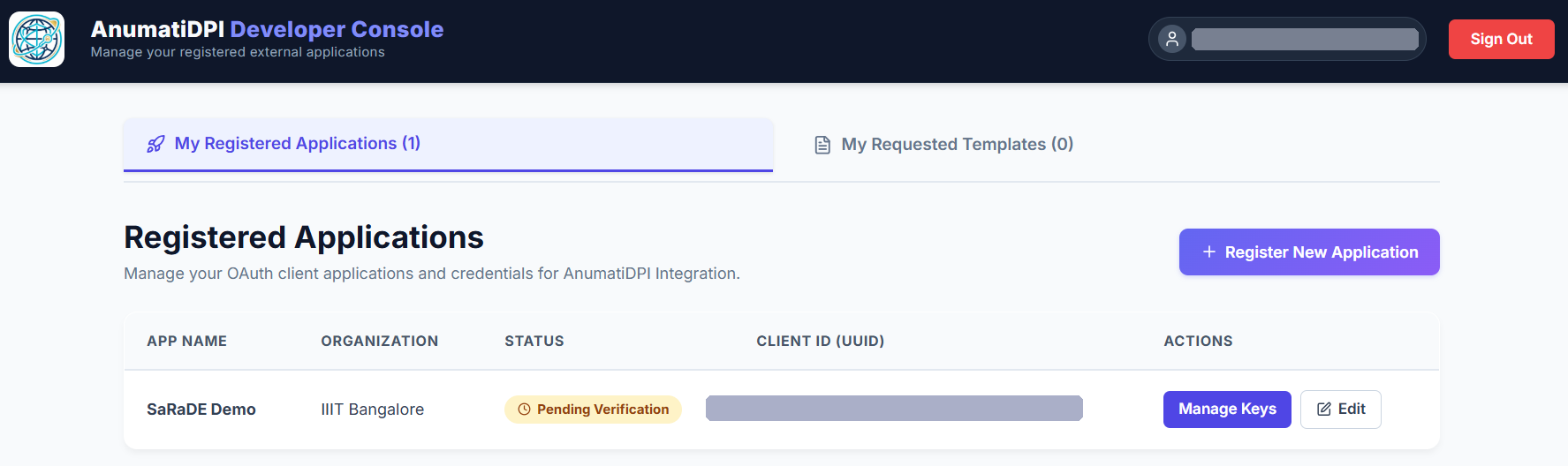}\\[2pt]{\footnotesize (c) Application pending verification}\end{minipage}\hfill\begin{minipage}[t]{0.24\textwidth}\centering
\includegraphics[width=\linewidth,height=0.17\textheight,keepaspectratio]{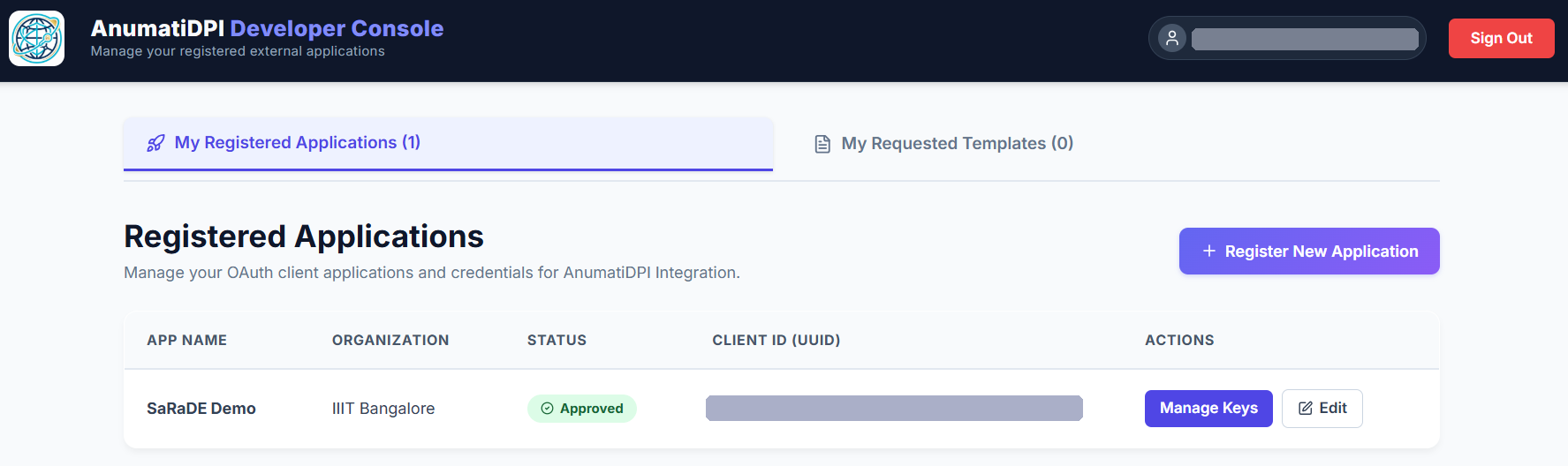}\\[2pt]{\footnotesize (d) Application approved}\end{minipage}
\caption{AnumatiDPI developer portal: (a) sign-in; (b) creating a template with guest prerequisites and type of sharing; (c, d) a registered application before and after verification. Email and client identifiers are redacted.}\label{fig:dev}
\Description{Screenshots of developer sign-in, a template creation dialog, and the registered applications list showing pending and approved states.}
\end{figure*}

\begin{figure*}[t]
\centering
\includegraphics[width=0.8\textwidth,keepaspectratio]{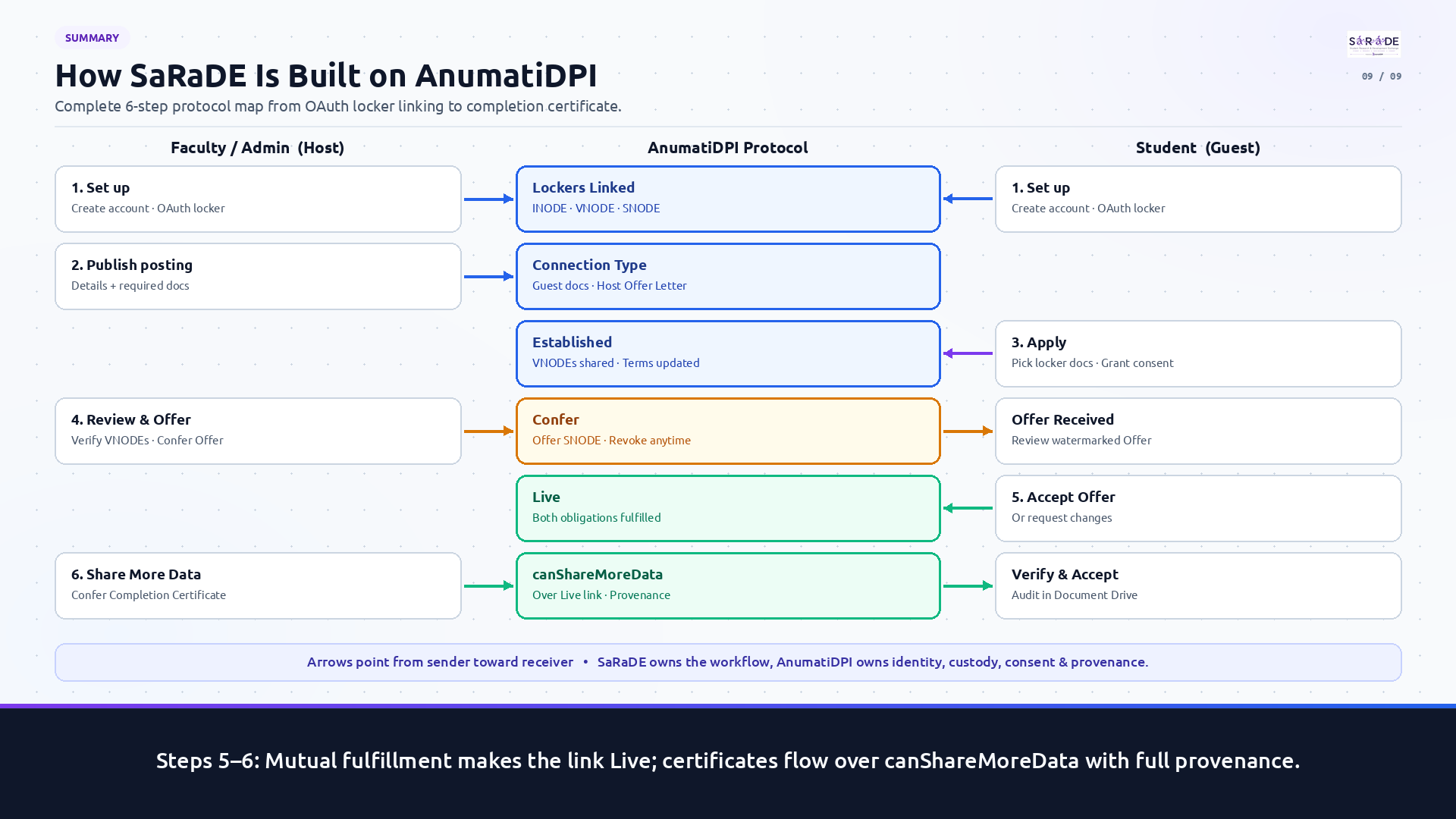}
\caption{How SaRaDE is built on AnumatiDPI: six steps from locker linking to a completion certificate. SaRaDE owns the workflow, and AnumatiDPI owns identity, custody, consent and provenance. Arrows point from sender to receiver.}\label{fig:map}
\Description{How SaRaDE is built on AnumatiDPI: six steps from locker linking to a completion certificate. SaRaDE owns the workflow, and AnumatiDPI owns identity, custody, consent and provenance. Arrows point from sender to receiver.}
\end{figure*}

\begin{figure*}[t]
\centering
\includegraphics[width=0.66\textwidth,keepaspectratio]{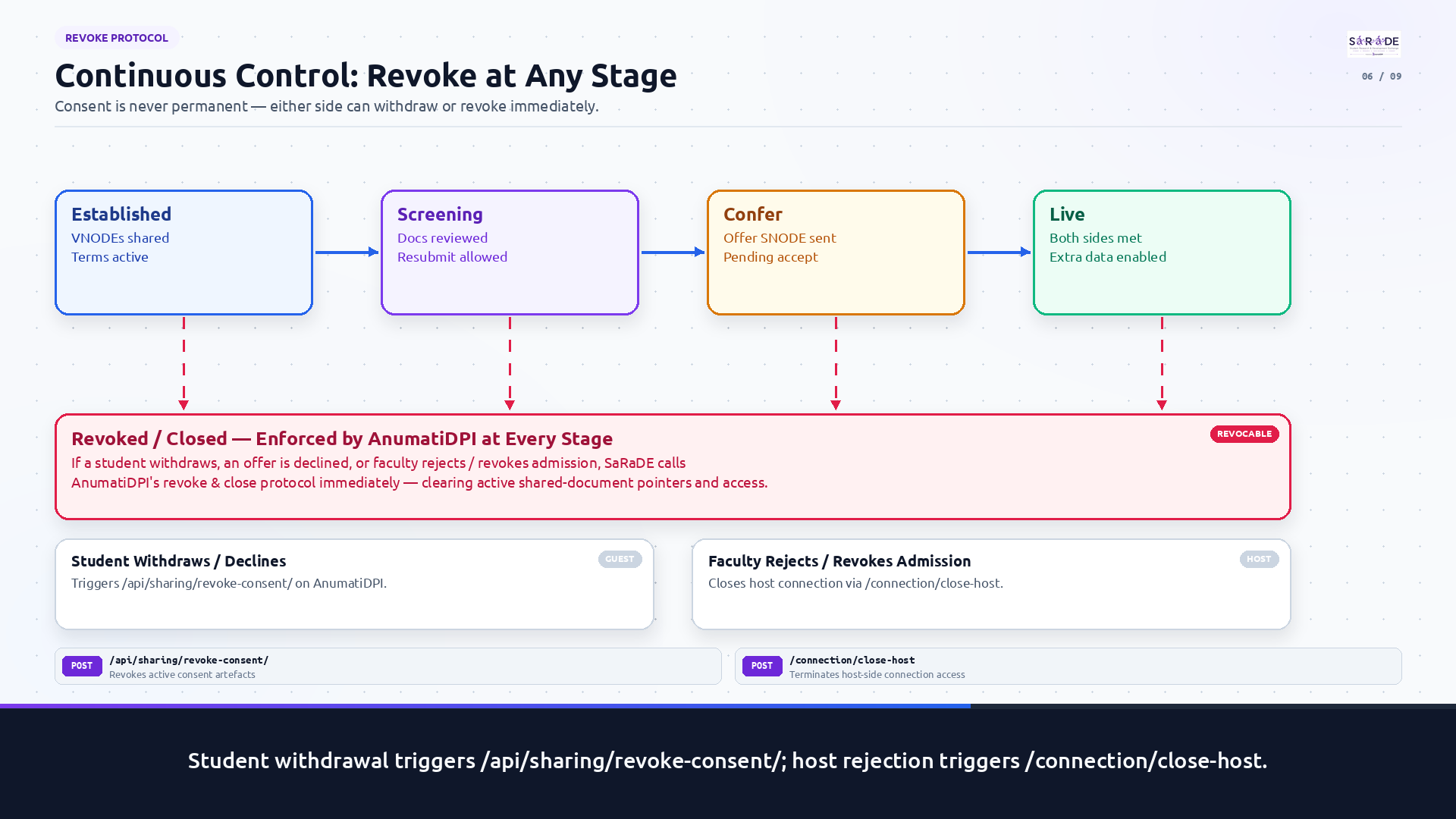}
\caption{Withdrawal at any stage: a student revokes consent, or faculty reject or close, from the established, screening, confer or live state.}\label{fig:revoke}
\Description{Withdrawal at any stage: a student revokes consent, or faculty reject or close, from the established, screening, confer or live state.}
\end{figure*}

\begin{figure*}[t]
\centering
\includegraphics[width=0.66\textwidth,keepaspectratio]{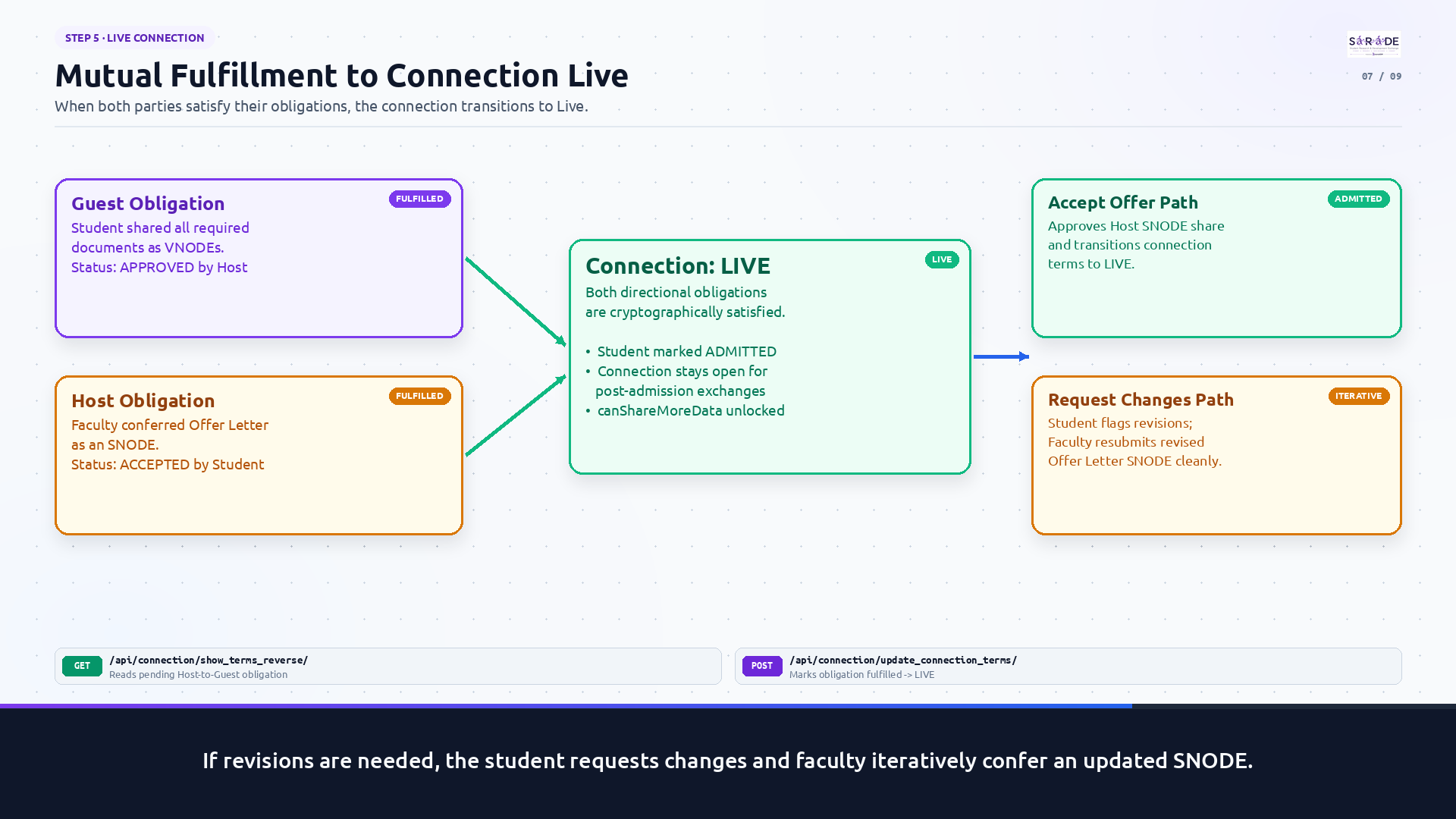}
\caption{Mutual fulfilment: the connection becomes live once the guest and host obligations are both met; the student may accept the offer or request changes.}\label{fig:livec}
\Description{Mutual fulfilment: the connection becomes live once the guest and host obligations are both met; the student may accept the offer or request changes.}
\end{figure*}

SaRaDE is available at \url{https://sarade.iiitb.ac.in}, and the demonstration walkthrough is linked in Appendix~\ref{app:materials}. Figure~\ref{fig:ui} shows the screens of one application cycle. Figure~\ref{fig:map} shows how SaRaDE is built on AnumatiDPI, Figures~\ref{fig:revoke} and~\ref{fig:livec} show withdrawal and mutual fulfilment, and Figure~\ref{fig:dev} shows the developer console through which applications are registered. Screens use sample data; account identifiers are redacted.

\begin{figure*}[t]
\centering
\begin{minipage}[t]{0.31\textwidth}\centering
\includegraphics[width=\linewidth,height=0.2\textheight,keepaspectratio]{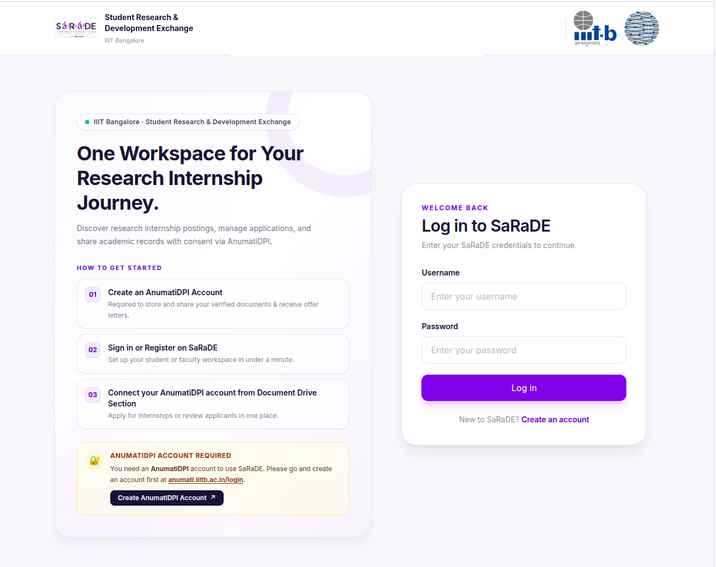}\\[2pt]{\footnotesize (a) Sign-in}\end{minipage}\hfill\begin{minipage}[t]{0.31\textwidth}\centering
\includegraphics[width=\linewidth,height=0.2\textheight,keepaspectratio]{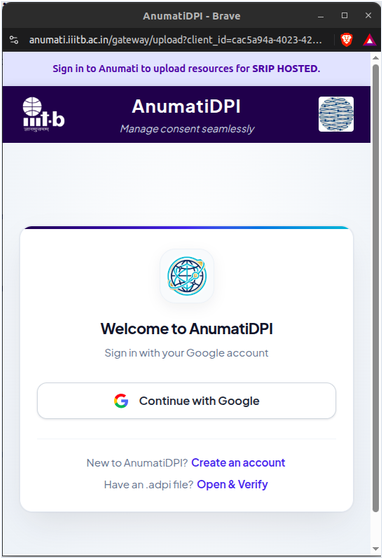}\\[2pt]{\footnotesize (b) Locker linking}\end{minipage}\hfill
\begin{minipage}[t]{0.31\textwidth}\centering
\includegraphics[width=\linewidth,height=0.2\textheight,keepaspectratio]{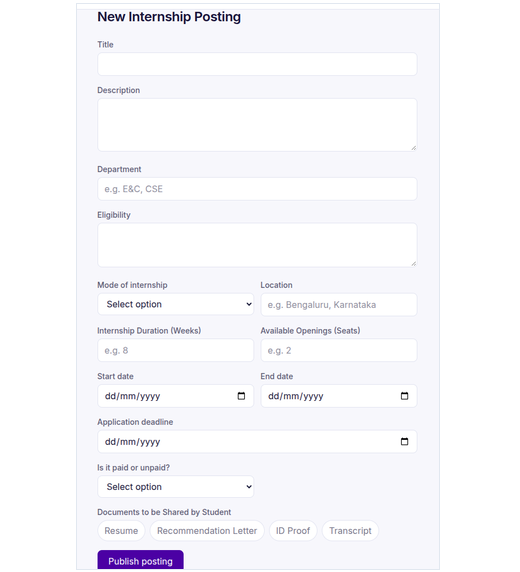}\\[2pt]{\footnotesize (c) Posting form}\end{minipage}\\[8pt]\begin{minipage}[t]{0.31\textwidth}\centering
\includegraphics[width=\linewidth,height=0.2\textheight,keepaspectratio]{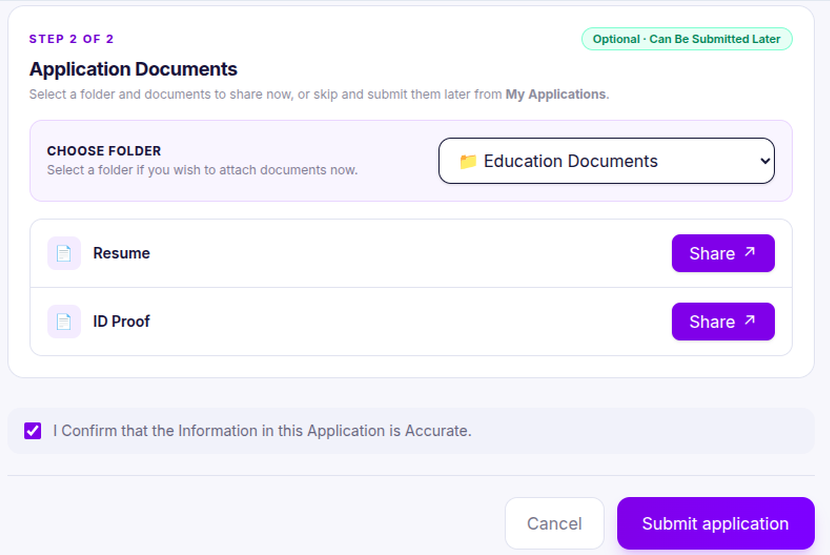}\\[2pt]{\footnotesize (d) Sharing by reference}\end{minipage}\hfill
\begin{minipage}[t]{0.31\textwidth}\centering
\includegraphics[width=\linewidth,height=0.2\textheight,keepaspectratio]{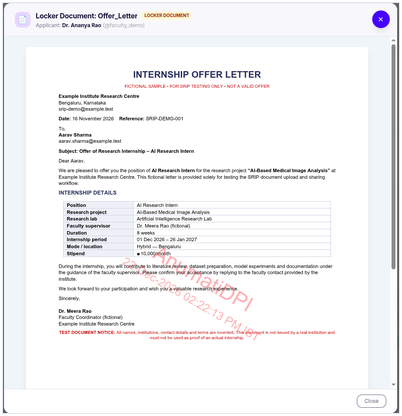}\\[2pt]{\footnotesize (e) Watermarked offer letter}\end{minipage}\hfill\begin{minipage}[t]{0.31\textwidth}\centering
\includegraphics[width=\linewidth,height=0.2\textheight,keepaspectratio]{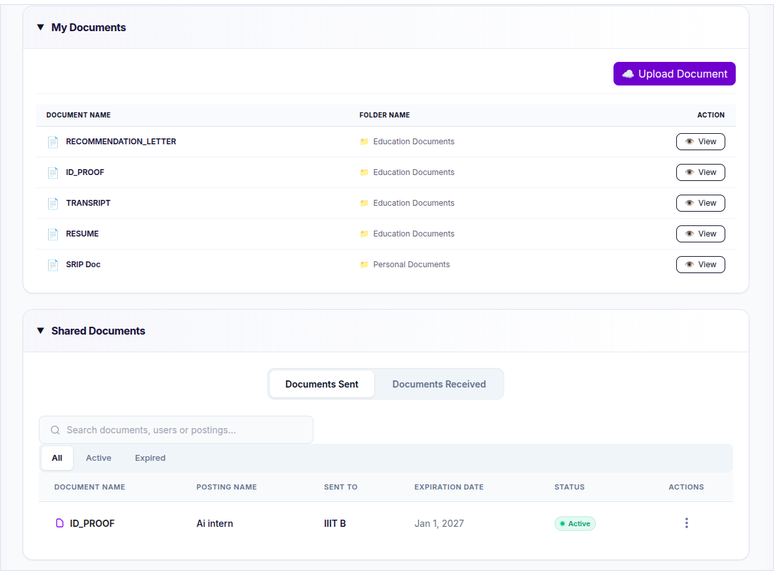}\\[2pt]{\footnotesize (f) Consent-artefact ledger}\end{minipage}
\caption{SaRaDE screens: (a) sign-in, which requires an AnumatiDPI account; (b) AnumatiDPI gateway for locker linking, where SaRaDE never sees credentials; (c) faculty posting form that defines the documents required; (d) application step in which the student shares references to verified documents from her locker, with no upload; (e) conferred offer letter viewed with a timestamp watermark (sample data); (f) document drive showing the consent-artefact ledger with expiry and status.}\label{fig:ui}
\Description{Six screenshots of the SaRaDE sign-in, locker-linking gateway, posting form, document sharing step, watermarked offer letter and document ledger.}
\end{figure*}


\end{document}